\documentclass[sn-vancouver-num,iicol]{sn-jnl}

\usepackage{graphicx}%
\usepackage{multirow}%
\usepackage{amsmath,amssymb,amsfonts}%
\usepackage{amsthm}%
\usepackage{mathrsfs}%
\usepackage{lineno}%
\usepackage[title]{appendix}%
\usepackage{xcolor}%
\usepackage{textcomp}%
\usepackage{manyfoot}%
\usepackage{booktabs}%
\usepackage{algorithm}%
\usepackage{algorithmicx}%
\usepackage{algpseudocode}%
\usepackage{listings}%
\usepackage{booktabs}%
\usepackage{makecell}%
\usepackage{siunitx}%

\theoremstyle{thmstyleone}%
\theoremstyle{thmstyletwo}%

\theoremstyle{thmstylethree}%

\begin{document}

\title[Article Title]{Experimental constraints on the thermodynamic response of quartz at multi-terapascal pressures}

\author*[1]{\fnm{M. G.} \sur{Gorman}}\email{martin.gorman@firstlightfusion.com}
\author[1]{\fnm{J. S.} \sur{Read}}
\author[2]{\fnm{R. F.} \sur{Smith}}
\author[3]{\fnm{S} \sur{Racioppi}}
\author[1]{\fnm{R. L.} \sur{Doherty}}
\author[1]{\fnm{V. B.} \sur{Martinez}}
\author[1]{\fnm{B.} \sur{Dias}}
\author[1]{\fnm{I.} \sur{East}}
\author[1]{\fnm{P.} \sur{Jarvis}}
\author[1]{\fnm{J.} \sur{Shadbolt}}
\author[1]{\fnm{K.} \sur{Osborn}}
\author[1]{\fnm{R.} \sur{Bordas}}
\author[1]{\fnm{H.} \sur{Doyle}}
\author[3,4]{\fnm{C. J.} \sur{Pickard}}
\author[1]{\fnm{J. S.} \sur{Skidmore}}

\affil[1] {\orgname{First Light Fusion}, \city{Oxford}, \postcode{OX5 1QU}, \country{United Kingdom}}
\affil[2] {\orgname{Lawrence Livermore National Laboratory}, \city{Livermore, California}, \postcode{94550}, \country{U.S.A.}}
\affil[3] {\orgname{Department of Materials Science and Metallurgy, University of Cambridge}, \city{Cambridge}, \postcode{CB30FS}, \country{United Kingdom}}
\affil[4] {\orgname{Advanced Institute for Materials Research, Tohoku University}, \city{Sendai}, \postcode{980-8577}, \country{Japan}}

\abstract{Accurate equation-of-state measurements at multi-terapascal (TPa) pressures are essential for understanding matter under the extreme conditions relevant to giant-planet interiors, planetary formation and inertial-confinement fusion. Quartz (SiO$_2$) is widely used as an impedance-matching standard, yet its shock and release response at multi-TPa pressures remains experimentally under-constrained. Here, we report high-precision Hugoniot measurements of shock-compressed quartz from 0.34 to 2.36 TPa, together with simultaneous isentropic sound-velocity measurements to 1.97 TPa. Our measurements bridge previous Z-machine and National Ignition Facility data, establishing a continuous experimental Hugoniot that becomes increasingly more compressible than the calculations underpinning the widely used quartz standard. The sound-velocity measurements further show that quartz follows a steeper release path than predicted by the current quartz release model. Reanalysis of published liquid-deuterium Hugoniot measurements using the revised quartz Hugoniot and release response shifts the inferred deuterium states to lower compression reducing the discrepancy between experiment and theoretical models. These results provide a self-consistent experimental constraint on the multi-TPa quartz EOS and improve the interpretation of quartz-referenced measurements.}

\maketitle

\section{Introduction}
Quartz is widely used as an impedance-matching standard for dynamic-compression measurements at extreme pressures. Above the onset of optical reflectivity on the principal Hugoniot, its shock velocity can be measured with high precision using velocity interferometry, making quartz a particularly valuable reference for high-energy-density experiments \cite{gaffney2018review,brygoo2015analysis}. The quartz equation of state (EOS) therefore underpins measurements of materials relevant to planetary science and inertial-confinement fusion, including capsule ablators \cite{millot2020high,kalita2023shock,barrios2010high}, magneto-inertial-fusion liner materials \cite{mccoy2020measurement}, and shock-compressed liquid deuterium \cite{fernandez2019shock}. Uncertainties in the quartz standard propagate directly into the pressure, density and internal energy inferred for these materials.

\begin{figure*}[t]
\centering
\includegraphics[width=1\textwidth]{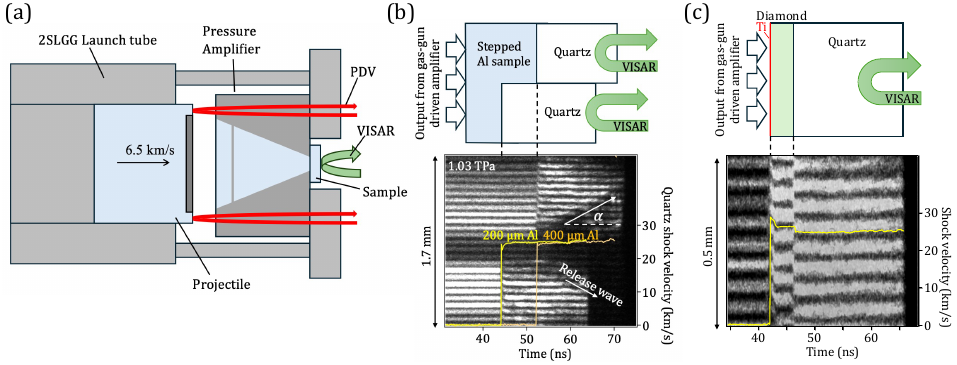}
\caption{\textbf{Experimental setup for a representative equation of state experiment using a pressure amplifier on a 2SLGG. (a)} A Ta projectile moving at 6.5 km/s impacts a pressure amplifier and sample package bolted near the launch barrel exit. The sample velocity history is probed using line-imaging VISAR \cite{celliers2023imaging} \textbf{(b)} Quartz EOS measurements were made relative to an aluminum standard using an Al step target with 200 $\mu$m / 400 $\mu$m Al layers and 500 $\mu$m z cut alpha quartz windows bonded to each Al layer (upper). Raw VISAR data from a 1 TPa Hugoniot measurement in quartz (lower) using an Al standard. A release wave with angle $\alpha$ was observed propagating through the shock compressed quartz. \textbf{(c)} Quartz EOS measurements were also made relative to a diamond standard where 120 $\mu$m (100) oriented single crystal diamonds were bonded to a 500$\mu$m z cut alpha quartz sample (upper). A 2 $\mu$m Ti layer was used between the amplifier output and diamond layer to provide initial reflectivity to the VISAR. Raw VISAR data from a 1 TPa Hugoniot measurement in quartz using a diamond standard (lower).}
\label{fig1}
\end{figure*}

Despite its widespread use, the response of quartz remains poorly constrained at multi-TPa pressures. Z-machine measurements by Knudson et al. established the principal Hugoniot to 1.6 TPa \cite{Knudson_PRL_2009}, while NVT (constant density) first-principles molecular-dynamics (FPMD) calculations at 2.4 and 3 TPa by Desjarlais et al. were subsequently used to extend the quartz standard to higher pressures \cite{desjarlais2017extension}. These calculations predict a steeper, less compressible continuation of the Hugoniot than is suggested by extrapolation of the experimental data. Nevertheless, the combined Z-data from Knudson and the extended FPMD calculations from Desjarlais represent the current widely used quartz standard for impedance matching studies in fields spanning inertial fusion \cite{fernandez2019shock,mccoy2016measurements}, planetary science \cite{crandall2020equation,mccoy2019hugoniot} and fundamental science \cite{crandall2020equation, lazicki2017shock}.
More recent National Ignition Facility measurements by Marshall et al. to 6.2 TPa instead indicate a more compressible response that lies closer to the extrapolated Z-machine trend \cite{marshall2019developing}. The difference between these experimental and theoretical descriptions leaves the quartz Hugoniot uncertain over the pressure range in which the calculated extension is widely used \cite{desjarlais2017extension,sjostrom2015orbital}. 

The release response of quartz introduces a second source of uncertainty. In impedance-matching experiments on lower-impedance samples, the inferred state depends on both the initial shocked-quartz state and the subsequent quartz release path \cite{knudson2013adiabatic,kerley2013calculation}. Isentropic sound velocities provide a direct local constraint on this response, but existing measurements extend only to approximately 1.4 TPa \cite{li2018continuous,sun2021sound}. The analytical release model developed by Knudson and Desjarlais was constrained experimentally at lower pressures and subsequently extended into the multi-TPa regime using first-principles calculations \cite{knudson2013adiabatic,Desjarlais2017} and has been widely used in impedance matching experiments to model the release of quartz from multi-TPa pressures \cite{fernandez2019shock,lazicki2017shock} . However, the validity of the release model has not been constrained experimentally at these higher pressures.

Here, we apply a recently demonstrated pressure-amplification technique \cite{gorman2026accessing} on a two-stage light gas gun (2SLGG) to measure the Hugoniot and isentropic sound velocity of quartz between 0.34 and 2.36 TPa. The Hugoniot measurements bridge the gap between previous Z-machine and National Ignition Facility data and establish a continuous experimental trend across three independent platforms. The sound-velocity measurements extend direct release constraints to 1.97 TPa and provide the first experimental determination of the Gr\"{u}neisen parameter of quartz in this regime. We use the combined measurements to revise the quartz Hugoniot and release response and reassess published liquid-deuterium Hugoniot data \cite{fernandez2019shock}, reducing the discrepancy between experimental and theoretical EOS predictions. 

\begin{figure}[h!]
\centering
\includegraphics[width=7cm]{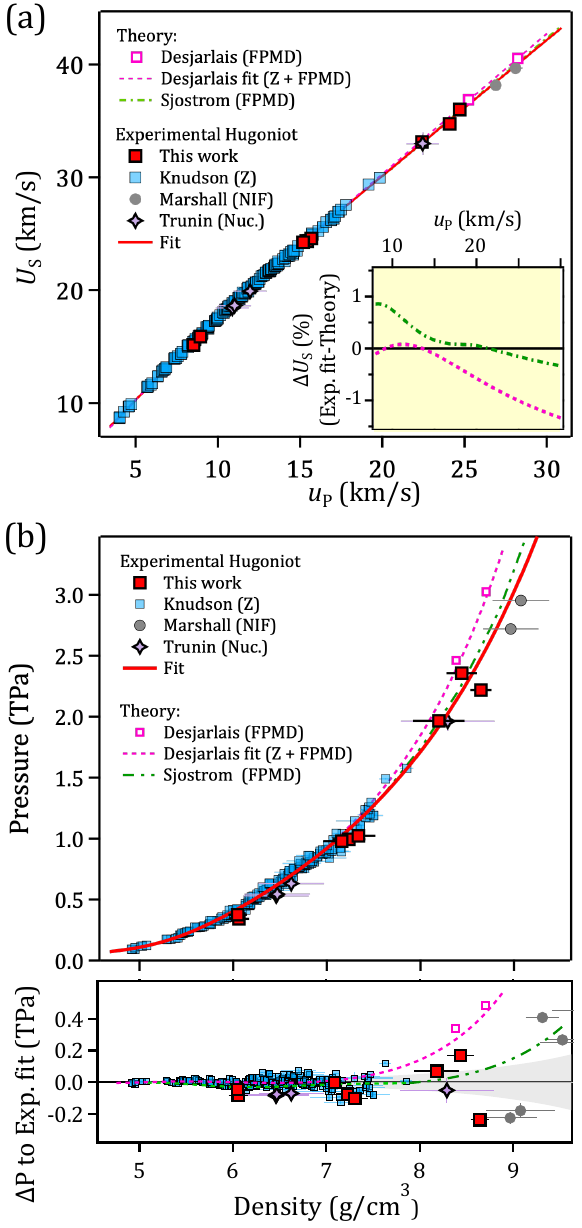}
\caption{\textbf{Quartz Hugoniot measurements and comparison with previous experiments and theoretical predictions.} \textbf{a)} $U_s$-$u_p$ data from the present work (red squares), the Z machine \cite{Knudson_PRL_2009} (blue squares), NIF \cite{marshall2019developing} (grey circles), and nuclear-explosion experiments \cite{trunin1994shock} (purple diamonds). Also shown are FPMD calculations from Desjarlais \textit{et al.} \cite{desjarlais2017extension} (open magenta squares), theoretical Hugoniot curves \cite{desjarlais2017extension,sjostrom2015orbital}, and a fit to the combined experimental dataset (red line). The inset shows the percentage difference between the theoretical relations and the experimental fit. \textbf{b)} Corresponding pressure--density representation, with residuals relative to the combined experimental fit shown below. The shaded band is the $1\sigma$ uncertainty obtained by Monte Carlo propagation of the fitted $U_s$-$u_p$ uncertainties through the Rankine--Hugoniot transformation.}
\label{fig2}
\end{figure}

\section{Results}
\subsection{Hugoniot measurements}
We performed eight experiments using the 38-mm-bore 2SLGG at First Light Fusion \cite{dias2026hypervelocity}. In each experiment, a 32-mm-diameter, 2-mm-thick tantalum projectile was accelerated to approximately 6.5 km/s and impacted a target assembly comprising a pressure amplifier and quartz sample package (Fig.~\ref{fig1}a). The pressure amplifier extends the accessible pressure range of conventional 2SLGG's through convergent shock amplification \cite{gorman2026accessing}. Mach reflections from the high-density walls of the amplifier converge towards the axis to form an intensified, planar Mach stem at the output surface, producing the spatially and temporally uniform drive required for precision EOS measurements. Four amplifier designs were used to generate quartz pressures between 0.34 and 2.36 TPa, corresponding to pressure enhancements of 2.4-16.6 relative to direct impact of quartz by the projectile. The shocked quartz states were determined by impedance matching to either aluminum or diamond reference standards. Spatially and temporally resolved velocity histories in the quartz samples and reference materials were measured using line-imaging VISAR \cite{celliers2023imaging}. Representative records and the corresponding target configurations are shown in Fig.~\ref{fig1}b),c). The uniformity of the shock drive, combined with the velocity sensitivity of the VISAR system, resulted in typical shock-velocity uncertainties of 0.5-1$\%$ in quartz and approximately 0.5$\%$ in the reference materials. At pressures between 0.34 and 1.0 TPa, quartz was measured relative to stepped Al-6061 reference foils (Fig.~\ref{fig1}b). The aluminum shock velocity was determined from the difference in shock transit time through the two steps, while the quartz shock velocity was measured directly from the VISAR record. The shocked aluminum state was calculated using its established EOS, and the quartz Hugoniot state was obtained by impedance matching to the aluminum reflected Hugoniot (see Methods). This configuration is consistent with that used in previous Z-machine measurements over a similar pressure range \cite{Knudson_PRL_2009}. At pressures between 1.0 and 2.36 TPa, quartz was measured relative to single-crystal (100) diamond reference windows (Fig.~\ref{fig1}c). The diamond shock velocity and quartz velocity were measured directly using line VISAR. The quartz Hugoniot state was then determined from the measured u$_p$ and quartz U$_s$ through the Rankine--Hugoniot relations. The aluminum and diamond reference configurations overlap near 1 TPa and give consistent quartz states, providing an internal check on the two independent measurement approaches. Further details of the target configurations and analysis are provided in the Methods. 

\begin{figure}[t!]
\centering
\includegraphics[width=7.5cm]{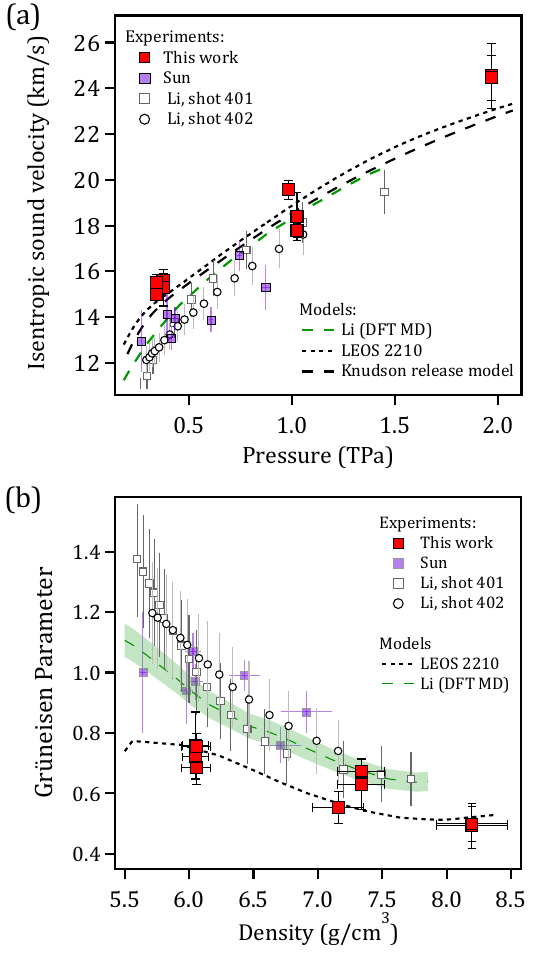}
\caption{\textbf{Isentropic sound velocity and Gr\"{u}neisen parameter of shocked quartz.} \textbf{(a)} Isentropic sound velocity as a function of Hugoniot pressure from the present work (red squares), together with previous lateral-release measurements from Sun \textit{et al.} \cite{sun2021sound} (purple squares and Li \textit{et al.} (white markers). The sound speeds inferred from the Knudson analytical release model \cite{knudson2013adiabatic,desjarlais2017extension} (dashed black curve), molecular-dynamics calculations from Li \textit{et al.} \cite{li2018continuous} (green dashed curve), and predictions from LEOS 2210 \cite{corey1998new} (black dotted curve) are shown for comparison. \textbf{(b)} Corresponding Gr\"{u}neisen parameter as a function of Hugoniot density, derived from the measured sound velocities and experimentally constrained Hugoniot. Molecular-dynamics calculations from Li \textit{et al.} \cite{li2018continuous} and predictions from LEOS 2210 \cite{corey1998new} are shown for comparison. Experimental symbols are as defined in \textbf{(a)}.}
\label{fig3}
\end{figure}

\begin{center}
\begin{table*}
\caption{\centering \large Summary of quartz Hugoniot data.}
\label{table:1}
\large
\begin{tabular}{ |p{1.5cm}|p{1.5cm}|p{1.9cm} |p{1.9cm}|p{1.9cm}|p{2.1cm}|p{2.1cm}|  }
 \hline
Shot ID:Ref & V$_{projectile}$ & U$_s^{standard}$ & U$_s^Q$ & u$_p^Q$ & P$^Q$ & $\rho^Q$ \\
 & (km/s) & (km/s) & (km/s) & (km/s) & (TPa) & (g/cm$^3$) \\
 \hline
 320:Al & 6.36 & 16.13$\pm$0.09 & 15.15$\pm$0.10 & 8.52$\pm$0.10 & 0.342$\pm$0.004 & 6.056$\pm$0.112  \\
 \hline
318:Al & 6.39 & 16.67$\pm$0.09 & 15.90$\pm$0.08 & 8.93$\pm$0.10 & 0.376$\pm$0.004 & 6.049$\pm$0.099 \\
 \hline
 327:Al & 6.4 & 24.47$\pm$0.07 & 24.35$\pm$0.24 & 15.42$\pm$0.09 & 0.995$\pm$0.008 & 7.235$\pm$0.177\\
 \hline
326:Al & 6.4 & 24.78$\pm$0.07 & 24.59$\pm$0.24 & 15.70$\pm$0.09 & 1.023$\pm$0.008 & 7.336$\pm$0.182  \\
 \hline
330:C & 6.3 & 25.66$\pm$0.15 & 24.25$\pm$0.23 & 15.26$\pm$0.16 & 0.980$\pm$0.012 & 7.158$\pm$0.198  \\
 \hline
 331:C & 6.3 & 33.95$\pm$0.20 & 33.13$\pm$0.32 & 22.40$\pm$0.23 & 1.967$\pm$0.024 & 8.195$\pm$0.275 \\
  \hline
 322:C & 6.4 & 35.82$\pm$0.08 & 34.75$\pm$0.12 & 24.09$\pm$0.09 & 2.219$\pm$0.009 & 8.645$\pm$0.114 \\
 \hline
323:C & 6.4 & 36.63$\pm$0.12 & 36.02$\pm$0.19 & 24.70$\pm$0.14 & 2.358$\pm$0.015 & 8.440$\pm$0.163  \\ 
 \hline
\end{tabular}
\end{table*}
\end{center}

The measured quartz states are listed in Table~\ref{table:1} and are compared with previous experimental and theoretical results in Fig.~\ref{fig2}. The present measurements overlap the Z-machine data and extend to 2.36 TPa, bridging the pressure gap to the National Ignition Facility measurements. The consistency across three independent driver platforms defines an experimental quartz Hugoniot over the multi-TPa regime. Figure~\ref{fig2}a compares the present measurements with previous data from the Z machine \cite{Knudson_PRL_2009, knudson2013adiabatic, desjarlais2017extension}, NIF \cite{marshall2019developing}, and underground nuclear-explosion experiments \cite{trunin1994shock}, together with the FPMD-based Hugoniot relations of Sjostrom \textit{et al.} \cite{sjostrom2015orbital} and Desjarlais \textit{et al.} \cite{desjarlais2017extension}. Fitting the combined experimental dataset gives
\begin{equation}
U_s = 6.1648 + 1.1997u_p - 2.4702u_p\exp(-0.37509u_p),
\label{eq:1}
\end{equation}
where \(U_s\) and \(u_p\) are expressed in km/s. This functional form is identical to that used by Desjarlais \textit{et al.} \cite{desjarlais2017extension}, allowing direct comparison with the FPMD-informed extension of the quartz Hugoniot. The experimental fit remains within 0.5$\%$ of the relation of Sjostrom \textit{et al.} between 0.5 and 3 TPa. By contrast, the Desjarlais relation departs progressively from the experimental trend above the range directly constrained by the Z-machine measurements, reaching a difference of approximately -1.5$\%$ in U$_s$ at 3 TPa (see Fig 2a), inset). Figure~\ref{fig2}b shows the same data and Hugoniot relations in pressure-density space. The present measurements extend beyond the highest-pressure Z-machine flyer-plate and underground nuclear-explosion data, reaching compressions greater than threefold and approaching the pressure range accessed at NIF. The experimental datasets follow a common compression trend represented by the combined fit, despite the use of different facilities and driver platforms. The pressure residuals in the lower panel of Fig.~\ref{fig2}b highlight the increasing differences between the experimental fit and the theoretical Hugoniots. The relation of Sjostrom \textit{et al.} remains close to the experimental fit, differing by approximately +50 GPa at 8.5 g/cm$^3$, although the difference also increases at the highest densities. At the same density, the Desjarlais relation predicts a pressure approximately 400 GPa higher than the experimental fit, with the difference approaching +500 GPa near 8.7 g/cm$^3$. The combined experimental dataset therefore indicates a substantially more compressible quartz Hugoniot than the Desjarlais extension under multi-TPa conditions.

\subsection{Sound velocity measurements}
In addition to determining the Hugoniot response, the line-imaging VISAR diagnostic enables measurement of the isentropic sound velocity in shocked quartz using the lateral-release method \cite{li2018continuous,sun2021sound}. Following shock compression, a release wave propagates inward from the sample edge at the local isentropic sound speed, producing a boundary between the shocked and laterally released regions in the VISAR record (Fig. \ref{fig1}b). The sound velocity is related to the measured angle of this boundary, $\alpha$, by \cite{li2018continuous}
\begin{equation}
C_s^2 = \left(U_s\tan\alpha\right)^2 + \left(U_s-u_p\right)^2,
\label{eq:sound_velocity}
\end{equation} 
where $U_s$ is the measured quartz shock velocity and $u_p$ is the particle velocity determined by impedance matching. Previous applications of the lateral-release method have predominantly used laser-driven compression \cite{sun2021sound}, for which drive durations below approximately 5 ns and lateral dimensions below approximately 100 $\mu$m restrict the spatial and temporal extent over which the release front can be measured. The present platform produces spatially uniform multi-TPa states over lateral dimensions exceeding 500 $\mu$m and durations of tens of nanoseconds, enabling sound-velocity measurements with typical uncertainties of approximately 2\% (see Methods section). 

The measured sound velocities are shown as a function of pressure in Fig. \ref{fig3}a, together with previous experimental measurements \cite{sun2021sound, li2018continuous} and predictions from existing quartz EOS and release models \cite{corey1998new,li2018continuous,Desjarlais2017}. The Knudson release model was developed from plate-impact experiments in which quartz was released into lower-impedance standards, providing discrete states along release paths from initial Hugoniot pressures between approximately 0.3 and 1.2 TPa \cite{knudson2013adiabatic,Desjarlais2017}. The associated sound-velocity curve is therefore not a direct measurement of the local sound speed, but the sound speed implied by the fitted release parameterization.

In our experiments, near 0.4 TPa, four measurements of sound velocities of approximately 15 km/s from two experiments are in good agreement with the LEOS 2210 tabular EOS model (black dotted curve) and the Knudson release model (black dashed curve) but notably higher than the previous measurements of Li et al. (white markers) and Sun et al. (purple squares). At 1 TPa, our sound-velocity measurements agree well with LEOS 2210 and the Knudson model (Fig. 3a)). At 1.97 TPa, however, we measure C$_S$=24.56 km/s, approximately 7$\%$ higher than the LEOS 2210 prediction and 8.5$\%$ higher than the value implied by the Knudson release model. This measurement extends direct experimental constraints on the isentropic response of shocked quartz beyond the pressure range of previous measurements and beyond the initial Hugoniot states used to calibrate the Knudson release parameterization.

The sound velocity determines the local slope of the release isentrope through
\begin{equation}
\left|\frac{dP}{du_p}\right|_S = \rho C_s.
\end{equation} 
where S denotes constant entropy, $\rho$ is the local material density along the release path and C$_s$ is the corresponding isentropic sound speed.
The higher sound velocity measured at 1.97 TPa implies a steeper quartz release in $P-u_p$ space than predicted by the Knudson release model. For impedance matching to low-impedance samples, this reduces the particle velocity accumulated during release and shifts the inferred sample state towards lower pressure and density.

The combined Hugoniot and sound-velocity measurements also enable determination of the thermodynamic Gr\"{u}neisen parameter, which characterizes the change in pressure with internal energy at constant volume. Along the Hugoniot, the Gr\"{u}neisen parameter is given by 
\begin{equation} \gamma = \frac{ 2\left[ V\left(\frac{dP}{dV}\right)_H + \frac{C_s^2}{V} \right] }{ P_H + \left(\frac{dP}{dV}\right)_H \left(V_0-V_H\right) }, 
\label{eq:gruneisen}
\end{equation} 
where V is the specific volume (1/$\rho$), $\left(dP/dV\right)_H$ is the local slope of the experimentally constrained Hugoniot at $(P_H,V_H)$. The resulting values are shown as a function of density in Fig. \ref{fig3}b. The Gr\"{u}neisen parameter decreases systematically with compression, falling from approximately 0.75 near 6 g/cm$^3$ to 0.49 at the highest measured density. This trend contrasts with the constant or weakly varying behavior commonly assumed for silica in the TPa regime \cite{hicks2006dissociation, mccoy2016measurements, millot2020high,Ye2024MgO} and shows that $\gamma$ continues to evolve over the pressure and density range investigated here, in agreement with LEOS 2210.

\subsection{Discussion}

The combined measurements show that both the Hugoniot and release components of the quartz standard require revision at multi-TPa pressures. The experimentally constrained Hugoniot is more compressible than the widely used extension of Desjarlais \textit{et al.} \cite{desjarlais2017extension}, which increasingly overestimates the pressure at a given density beyond the range constrained by the earlier Z-machine measurements.
The sound velocity measurements also reveal that above approximately 1 TPa, the local quartz release is steeper in $P-u_p$ space than predicted by the analytical release model of Knudson and Desjarlais \cite{knudson2013adiabatic, Desjarlais2017}. These differences affect impedance-matching measurements in opposing directions. Revising the Hugoniot alone shifts the inferred states of lower-impedance samples towards higher compression, whereas the steeper release reduces the particle velocity accumulated during release and shifts the inferred states towards lower compression. The two components must therefore be revised consistently when reassessing measurements made using quartz as a standard. The sound-velocity measurements also constrain the thermodynamic response of shocked silica. When combined with the measured Hugoniot, they show that the Gr\"{u}neisen parameter decreases to $\gamma=0.49$ at 1.97 TPa, below the constant value of 0.64 commonly assumed for silica at multi-TPa pressures \cite{hicks2006dissociation, brygoo2015analysis, barrios2010high, mccoy2020measurement}. Because the Gr\"{u}neisen parameter governs the thermal-pressure contribution and adiabatic response of shocked silica \cite{ocampo2025sound}, its continued decrease has implications not only for modeling shock release, but for the behavior of silicate-rich material during giant planetary impacts \cite{kraus2012shock,stewart2020shock} and the habitability of rocky Super-Earths \cite{guarguaglini2021electrical}. The measurements provide a new experimental benchmark for planetary EOS models and show that a constant-$\gamma$ description can misrepresent the thermal and isentropic response of silica under multi-TPa conditions.

\begin{figure}[t!]
\centering
\includegraphics[width=7.5cm]{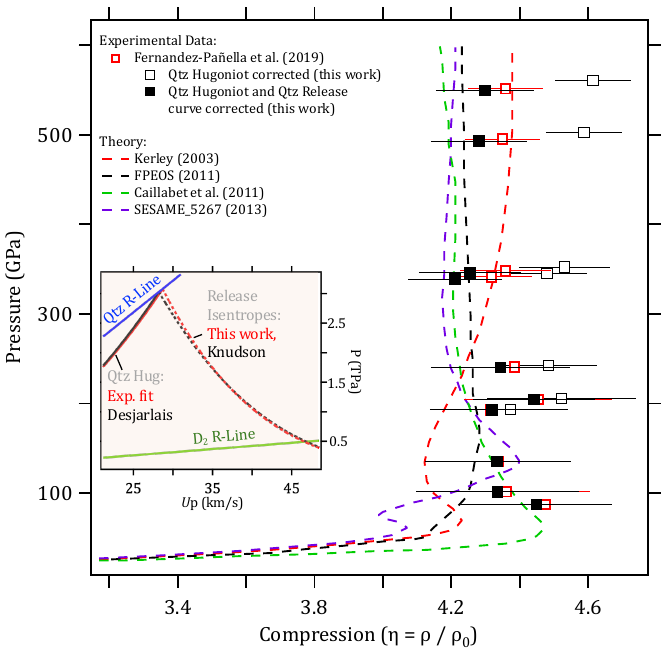}
\caption{
\textbf{Effect of the revised quartz standard on liquid deuterium.} \textbf{(a),} Principal Hugoniot states. Red squares show the states originally reported by Fern\'andez-Pa\~nella et al. \cite{fernandez2019shock}; white squares include only the revised quartz Hugoniot, and black squares include both the revised Hugoniot and release response. The curves show the corresponding theoretical predictions \cite{saumon2013sesame, caillabet2011multiphase, hu2011first, kerley2003equations}. The inset shows the impact in the impedance matching analysis using the Hugoniot and release model from this work compared with the Knudson-Desjarlais Hugoniot and release model. The Hugoniot from this work is more compressible and the release isentrope is steeper relative to Knudson and Desjarlais. The Rayleigh lines (labeled R-line) for quartz and D$_2$ are shown.} 
\label{fig4}
\end{figure}

The practical consequences of revising the quartz standard are illustrated by previously reported measurements of liquid deuterium, whose high-pressure response provides a sensitive test of theoretical descriptions of molecular dissociation and ionization \cite{kerley2003equations}. Fern\'andez-Pa\~nella \textit{et al.} measured the deuterium Hugoniot to approximately 550 GPa using quartz as an impedance-matching standard \cite{fernandez2019shock}. Their analysis used the Desjarlais extension to determine the initial shocked-quartz state and the Knudson--Desjarlais model to calculate its subsequent release (red squares in Fig. \ref{fig4}a)). We reanalyzed these measurements using the experimentally constrained quartz Hugoniot developed here and a modified high-pressure release response constrained by the present sound-velocity measurements (Methods and Fig.~\ref{fig4}a). Revising the quartz Hugoniot alone increases the inferred deuterium compression by approximately 2-8$\%$, with the largest changes at the highest pressures (white squares). Incorporating the revised release response produces a larger correction in the opposite direction, such that the fully revised states lie approximately 1-3$\%$ below the compressions originally reported (black squares). The three lowest-pressure points remain largely unchanged because their corresponding quartz states lie near 600 GPa, where the revised Hugoniot and release response are close to the original treatment. The inset to Fig.~\ref{fig4}a shows how the revised quartz Hugoniot and release description alter the impedance-matching construction for the highest-pressure deuterium measurement of Fern\'andez-Pa\~nella \textit{et al.}. The reanalyzed deuterium states now follow the theoretical compression trends more closely across the measured pressure range. 

\section{Conclusion}
Simultaneous Hugoniot and isentropic sound-velocity measurements provide new experimental constraints on quartz at multi-TPa pressures. Together with previous Z-machine and NIF data, the measurements establish a consistent Hugoniot that is more compressible than the commonly used Desjarlais extension. The sound-velocity measurements further show that the high-pressure quartz release is steeper than predicted by existing descriptions and constrain the thermodynamic Gr\"{u}neisen parameter to be continually decreasing in the TPa regime. Applying the revised quartz standard to previously reported deuterium equation-of-state measurements reduces the discrepancies with theoretical predictions, indicating that the earlier differences arose, at least in part, from limitations in the quartz reference response. The revised Hugoniot and release response therefore provide a more accurate basis for interpreting quartz-referenced measurements of low-impedance materials relevant to inertial-confinement fusion and planetary science. The present experiments also establish two-stage light-gas guns as a viable platform for producing the spatially uniform, long-duration states required for precise Hugoniot and sound-velocity measurements at multi-TPa pressures. This capability complements large laser and pulsed-power facilities and enables systematic investigation of equations of state under extreme conditions.

\section{Methods}

\subsection{Experimental Methods}
Experiments were performed using the 38 mm bore diameter two-stage light-gas gun at First Light Fusion in Oxford, UK. The amplifier is earth-mounted such that it is located approximately 5 cm from the exit of the gun's launch tube. The center of the amplifier is aligned with the center of the launch tube to a tolerance of 20 $\mu$m using translation mechanisms on the mounting hardware. The static tilt of the amplifier relative to the launch tube axis is also aligned to $\sim 0.1^{\circ}$ by shining an alignment laser down the launch tube and adjusting the target mount until a reflection is observed at the entrance to the launch tube. Upon projectile impact, signals are sent to a fast oscilloscope, and the temporal spread between signals is used to determine the impact tilt. The typical timing spread between the shorting of the ionization pins was $\sim 30$ ns, corresponding to an average impact tilt of $\sim 0.3^{\circ}$. A low impact tilt is critical for amplifier performance, as tilts of $>0.5^{\circ}$ have previously been shown to introduce a systematic variation of several percent across the amplifier output \cite{gorman2026accessing}. 
Z-cut alpha quartz single crystals with initial density 2.65 g/cm$^3$ were purchased from Asphera and had anti-reflection coatings applied to one side at 532 nm. Type 1a single crystal diamonds (100)-oriented were obtained from Almax Easylab and had an anti reflection coating applied on one side with the refractive index matched to that of alpha quartz at 532 nm.  The 200$\mu$m Al samples were rolled foils obtained from Goodfellow.

\subsection{Combined experimental Hugoniot fit}
The combined experimental Hugoniot was obtained by fitting all experimental data \cite{knudson2013adiabatic,Knudson_PRL_2009,desjarlais2017extension,marshall2019developing,trunin1994shock} including this work to Eq.~\ref{eq:1} using weighted nonlinear least squares.  The Hugoniot data of \cite{hicks2005shock} was not used in the experimental fit due to apparent systematic offset in the compression dataset relative to more recent studies. The data were weighted by their experimental uncertainties in $U_s$; uncertainties in $u_p$ were not included in the weighting. The fitted coefficients and their one-standard-deviation uncertainties are given in Table~\ref{tab:hugoniot_fit}.
A plot of all the data used and comparison to the tabular EOS model LEOS 2210 and other models up to 6 TPa can be found in figure S6. 

\begin{table}[ht] 
\centering 
\caption{Coefficients of the combined experimental quartz Hugoniot fit, $U_s=a+b u_p-c u_p\exp(-d u_p)$, where $U_s$ and $u_p$ are in $\mathrm{km/s}$. Uncertainties correspond to one standard deviation returned by the weighted nonlinear least-squares fit.} \label{tab:hugoniot_fit} 
\renewcommand{\arraystretch}{1.25} \begin{tabular*}{\columnwidth}{@{\extracolsep{\fill}}cc} \hline Coefficient & Value \\ \hline $a$ & $6.1648 \pm 0.0582$ \\ $b$ & $1.1997 \pm 0.00332$ \\ $c$ & $2.4702 \pm 0.0389$ \\ $d$ & $0.37509 \pm 0.00504$ \\ \hline 
\end{tabular*}
\vspace{-30pt}
\end{table}

\subsection{Pressure Amplifiers}
Four pressure-amplifier designs, denoted APEX 1–4, were used to generate quartz pressures from 0.34 to 2.36 TPa. Their operating principles have been described in detail previously \cite{gorman2026accessing}; only the principal design features and loading conditions are summarized here.

APEX 1 and 2 consisted of tantalum conical anvils filled with PMMA resin, with cone angles of 45$^{\circ}$ and 50$^{\circ}$, respectively. Impact by the tantalum projectile at approximately 6.5 km/s generated converging Mach reflections that formed a planar Mach stem at the amplifier output. These designs produced quartz pressures of 0.34–0.38 TPa over an approximately 3-mm-diameter planar region, with a loading duration of approximately 70 ns and pressure-amplification factors of 2.4–2.6.

APEX 3 used a 74$^{\circ}$ cone containing an embedded tantalum layer to increase the pressure generated by shock convergence. This design produced a peak quartz pressure of approximately 1 TPa over an approximately 2-mm-diameter planar region, maintained for approximately 40 ns, corresponding to a pressure-amplification factor of approximately 7.

APEX 4 used a 61.6$^{\circ}$ cone with an embedded tantalum layer and a greater degree of convergence, giving an output diameter of 725 $\mu$m. It produced peak quartz pressures of approximately 2.4 TPa over an approximately 500 $\mu$m diameter planar region, with a loading duration of approximately 10 ns and a pressure-amplification factor of approximately 17.
The schematics for each design are shown in Figure S5.

\subsection{Impedance Matching}
For experiments that used an Al standard, We used the previously reported Al Hugoniot from Ref \cite{desjarlais2017extension} which came from a linear fit to all experimental data up to multi-TPa pressures and had the form $U_s = 6.022 + 1.189 u_p$. 

Previous studies have discussed the range of available tabular carbon EOS models and shown that the inferred sample state in impedance-matching analyses can be sensitive to the chosen model \cite{marshall2019developing,millot2020high}. For experiments employing diamond as the impedance-matching standard, we use the Hugoniot derived from LEOS 9061, a multiphase carbon EOS constructed using the theoretical framework and data of Benedict \textit{et al.} \cite{benedict2014multiphase}. LEOS 9061 provides a good representation of high-pressure laser-shock measurements of diamond and is therefore appropriate for the pressure range accessed in the present experiments \cite{millot2018measuring}. 

When impedance matching between a sample and a reference, for simplicity, the release of the standard material is often approximated by using a reflected Hugoniot rather than using a release isentrope. While this has shown to be a good approximation in some materials up to pressures of few hundred GPa \cite{nellis2003equation}, differences between the two approaches become apparent at more extreme pressures due to the increasing thermal contribution to the overall pressure from the reflected Hugoniot. To correct for this effect in this work, we used LEOS 9061 to calculate the pressure difference between the determined sample state when using a release isentrope versus a reflected Hugoniot as a function of Hugoniot pressure (figure S2). We found that the pressure correction to the quartz Hugoniot state was of order 10 GPa at 2000 GPa. For the experiments which used Al references, the Hugoniots of Al and quartz were found to be so similar that the pressure correction between the two methods (reflected shock approximation vs release isentrope) was negligible over the pressure range studied.

Uncertainties in the impedance-matched quartz states were determined using Monte Carlo propagation. For each measurement, the shock velocities in the reference standard and quartz were independently sampled from normal distributions defined by their measured values and corresponding uncertainties. The impedance-matching calculation was repeated for 10,000 realizations, with the intersection between the quartz Rayleigh line and the release or reflected-Hugoniot response of the reference standard determined in each realization. The quartz pressure and density were then calculated from the Rankine-Hugoniot relations. The values and uncertainties reported in Table~\ref{table:1} are the means and standard deviations, respectively, of the resulting distributions in $u_p$, $P$ and $\rho$
 
\subsection{Line VISAR}
Two Mach Zender interferometers are used to split and recombine reflected light from the target in a similar configuration to previous configurations \cite{celliers2023imaging} and data are collected on two Sydor ROSS 2000 streak cameras. Final optics of 100 mm focal length (f/2) and 250 mm (f/5) were used to achieve a field-of-view (FOV) of between 2-5 mm depending on which amplifier design was being used in the experiment. Typical sweep window durations ranged from 50-200 ns. For the shots which used an Al standard, the shock velocity of the Al sample was determined by a transit time measurement across an Al step (Fig. 1b)).  The measurement relies on resolving the centroid of two temporal features on a single streaked data record which can be achieved with a temporal resolution greater than the streak camera resolution for a given sweep window \cite{smith2023laser}. Although two centroids can be determined to $<$ 0.01 pixels, the resolution assumed in this work was conservatively taken to be 0.5 pixels which gave a temporal resolution of 9.95 ps for a 50 ns sweep window and 43.1 ps for a 200 ns sweep window respectively.

As the Al samples were bonded with glue, the Al transit time had to be corrected for the transit time through the known thickness of glue (typically $\sim$2$\mu$m) that was determined by using an EOS for epoxy. Typical timing corrections were approximately 50 ps.  With Al thickness uncertainties of 0.5 $\mu$m, the shock velocity uncertainties in Al samples were typically 0.07 km/s. Details of the measured glue layers and transit time data are shown in table S1. 

The velocity resolution of each streak camera is largely set by the choice of etalons in each experiment. In the highest pressure experiments, where apparent velocities in diamond reach $>$ 80 km/s, one insensitive etalon with velocity per fringe (VPF) of 25.012 km/s or 16.449 km/s was typically used in combination with a more sensitive etalon.  For the lower pressure shots both etalons were chosen to have higher velocity sensitivity with VPF's typically between 3.325 km/s and 6.374 km/s.  The apparent velocity as measured by VISAR was corrected to the true shock velocity in diamond and quartz by dividing the apparent velocity by the refractive index $n$ of the specific material. For diamond $n$ was taken to be 2.426 and for alpha quartz $n$ was taken to be 1.547 \cite{millot2020high}. Using a fringe position uncertainty of 5$\%$ of the vacuum VPF meant that typical shock velocity uncertainties ranged from 0.13-0.34 km/s and 0.11-0.49 km/s in diamond and quartz respectively. Representative VISAR data for 0.4 TPa, 1 TPa and 2.4 TPa using Al and diamond standards are shown in Fig. S3.

\subsection{Sound-velocity and Gr\"uneisen-parameter determination} 

The line-imaging VISAR system recorded the reflecting shock front as it propagated through the quartz sample. Upon reaching the edge of the sample, a lateral release wave entered the shocked quartz and propagated towards the center of the sample. The associated pressure release caused a reduction in the VISAR reflectivity, allowing the trajectory of the release front to be determined from the VISAR streak record. The procedure used to extract the release-front trajectory is illustrated in Supplementary Fig.~S4. Intensity lineouts were taken along the time axis of individual bright VISAR fringes. For each lineout, the termination of the fringe was defined as the position at which the intensity fell below a fixed baseline. The corresponding time and spatial position were recorded for each fringe, producing a set of points describing the release-front trajectory in the streak-image coordinate system. A straight line was fitted to these points, and the resulting gradient, $\Delta x_{\mathrm{pix}}/\Delta t$, and its uncertainty were used in the subsequent analysis. The spatial coordinate was converted from pixels using the spatial calibration of the corresponding streak camera. The angle $\alpha$ between the release front and the shock-propagation direction was determined from 

\begin{equation} \tan\alpha = \frac{X}{Y} = \frac{M}{U_s} \left( \frac{\Delta x_{\mathrm{pix}}}{\Delta t} \right), \label{eq:release_angle} \end{equation}

where $M$ is the VISAR spatial calibration, $\Delta x_{\mathrm{pix}}/\Delta t$ is the gradient of the fitted release-front trajectory, and $U_s\Delta t$ is the distance traveled by the shock over the same time interval. The VISAR field of view was spatially calibrated for each streak camera by imaging a Thorlabs reticle with known feature spacings positioned at the sample plane. The sound velocity in the shocked quartz was calculated using Eq.~\ref{eq:sound_velocity}, with $U_s$ determined from the VISAR measurement, $u_p$ obtained from the impedance-matching analysis, and $\alpha$ determined from the fitted release-front trajectory. Uncertainties in the sound velocity were evaluated by Monte Carlo propagation. In each realization, $U_s$, $u_p$, the fitted release-front gradient, and the VISAR spatial calibration were sampled from distributions defined by their measured values and one-standard-deviation uncertainties. Correlations between $U_s$ and $u_p$ arising from the impedance-matching analysis were retained where applicable. The sound velocity was recalculated for 20000 realizations using Eq.~\ref{eq:sound_velocity}. The reported sound velocity and its uncertainty correspond to the mean and standard deviation of the resulting distribution, respectively. The Gr\"uneisen parameter was calculated from the measured pressure, density, and sound velocity using Eq.~\ref{eq:gruneisen}. The local Hugoniot derivative, $\left(\mathrm{d}P/\mathrm{d}V\right)_H$, was evaluated analytically from the combined experimental $U_s$--$u_p$ fit. Its uncertainty was determined using a further 20{,}000 Monte Carlo realizations, in which the experimental observables and the parameters describing the Hugoniot fit were sampled from their respective uncertainty distributions. The Gr\"uneisen parameter was recalculated for each realization, and the reported value and uncertainty were taken as the mean and standard deviation of the resulting distribution, respectively. The numerical results are provided in Supplementary table~S2.
For the highest pressure data points (s322 $\&$ S323) which had quartz windows centered on the amplifier output, no clear release was observed in the VISAR record. For Shot 331, the quartz window was translated to the edge of the amplifier output such that there was a clear quartz / vacuum interface at the edge of the amplifier output, a sharp release wave was observed, enabling a sound velocity measurement at 1.97 TPa. 

\subsection{Quartz release model and deuterium reanalysis}
The liquid-deuterium Hugoniot states reported by Fern\'andez-Pa\~nella et al.~\cite{fernandez2019shock} were reanalyzed using the original experimental observables. For each measurement, the reported quartz and deuterium shock velocities were used to repeat the impedance-matching calculation. The initial shocked quartz state was determined using the combined experimental quartz Hugoniot obtained in this work. 

Quartz release paths were calculated using the analytical Mie--Gr\"uneisen linear-reference (MGLR) model of Knudson and Desjarlais \cite{knudson2013adiabatic,Desjarlais2017}. In this formulation, the release response from each shocked state is described relative to a linear reference Hugoniot, \begin{equation} U_s=C_{01}+Su_p, \end{equation} where \(S\) is a constant slope and \(C_{01}\) is selected such that the reference Hugoniot passes through the initial shocked state. States away from the reference curve are described by \begin{equation} P(V,E)=P_{\mathrm{ref}}(V) +\frac{\Gamma_{\mathrm{eff}}}{V} \left[E-E_{\mathrm{ref}}(V)\right], \end{equation} where \(P_{\mathrm{ref}}\) and \(E_{\mathrm{ref}}\) are the pressure and specific internal energy on the reference Hugoniot, \(V\) is the specific volume, and \(\Gamma_{\mathrm{eff}}\) controls the departure of the release isentrope from the reference curve. The reference-Hugoniot slope was fixed at the published value \(S=1.197\). For quartz shock velocities below 25 km/s, \(\Gamma_{\mathrm{eff}}\) was calculated using the original Knudson--Desjarlais parameterization, which is consistent with the present sound-speed measurements up to approximately \(1~\mathrm{TPa}\). At higher shock velocities, the published model under-predicts the measured sound speed. An \(\Gamma_{\mathrm{eff}}\) of 0.47 was found to replicate the highest measured sound velocity measurement at 1.97 TPa.  For pressures higher than this value a constant \(\Gamma_{\mathrm{eff}}\) = 0.47 was assumed. Between 1-1.97 TPa, \(\Gamma_{\mathrm{eff}}\) was linearly interpolated between the 0.582 derived from the Knudson-Desjarlais parameterization and the \(\Gamma_{\mathrm{eff}}\) = 0.47 of this work. A table with the details of the deuterium reanalysis can be found in table S3.

\clearpage
\nolinenumbers
\onecolumn

\setcounter{section}{0}
\setcounter{figure}{0}
\setcounter{table}{0}
\setcounter{equation}{0}

\renewcommand{\thesection}{S\arabic{section}}
\renewcommand{\thefigure}{S\arabic{figure}}
\renewcommand{\thetable}{S\arabic{table}}
\renewcommand{\theequation}{S\arabic{equation}}

\begin{center}
{\LARGE\bfseries Supplementary Information}
\end{center}

\maketitle

\section{Exploratory FPMD calculations of dense SiO$_2$}

To complement our experimental observations, we performed exploratory FPMD calculations of SiO$_2$ at multi-TPa pressures. The $NPT$ molecular dynamic (MD) simulations were performed using the Ephemeral Data Derived Potentials (EDDPs)~\cite{Pickard2022, salzbrenner2023}. These machine-learned interatomic potentials were trained on Density Functional Theory (DFT) energies using CASTEP~\cite{Clark2005}, version 24.1. For the DFT calculations, a plane-wave cutoff of 3500 eV was used, in combination with a $\mathbf{k}$-point spacing of $2\pi\times 0.02$\,\AA${}^{-1}$, \textsc{CASTEP} and the rSCAN~\cite{Bartok2019} exchange--correlation functional.

Due to the extreme pressures targeted for these calculations, we used the on-the-fly pseudopotential generator in CASTEP reducing the core radii of Si and O to 1.05 and 0.9 bohr respectively, and including only the 1s orbitals in pseudopotentials, while treating explicitly the other electrons (2s$^2$2p$^6$3s$^2$3p$^2$ for Si and 2s$^2$2p$^2$). The resulting pseudopotentials were:

Si~$3|1.05|60|80|120|20N:30N:21N:31N(qc=26)$

O~$3|0.90|60|80|120|20N:21N(qc=28)$

The EDDPs were trained on 28,000 random structures generated using AIRSS ~\cite{Pickard2006}, and $\sim$12,000 optimized and shaken structures through the process. For the random generation, the atomic volumes were constrained between 1.5 and 5 \AA$^3$, to cover the range of densities between $\sim$0.5 TPa and $\sim$5 TPa. In total, over 40,000 structures were sampled in our calculations and used for the training of SiO$_2$. 

\begin{figure}[htb]
\centering
\includegraphics[width=12cm]{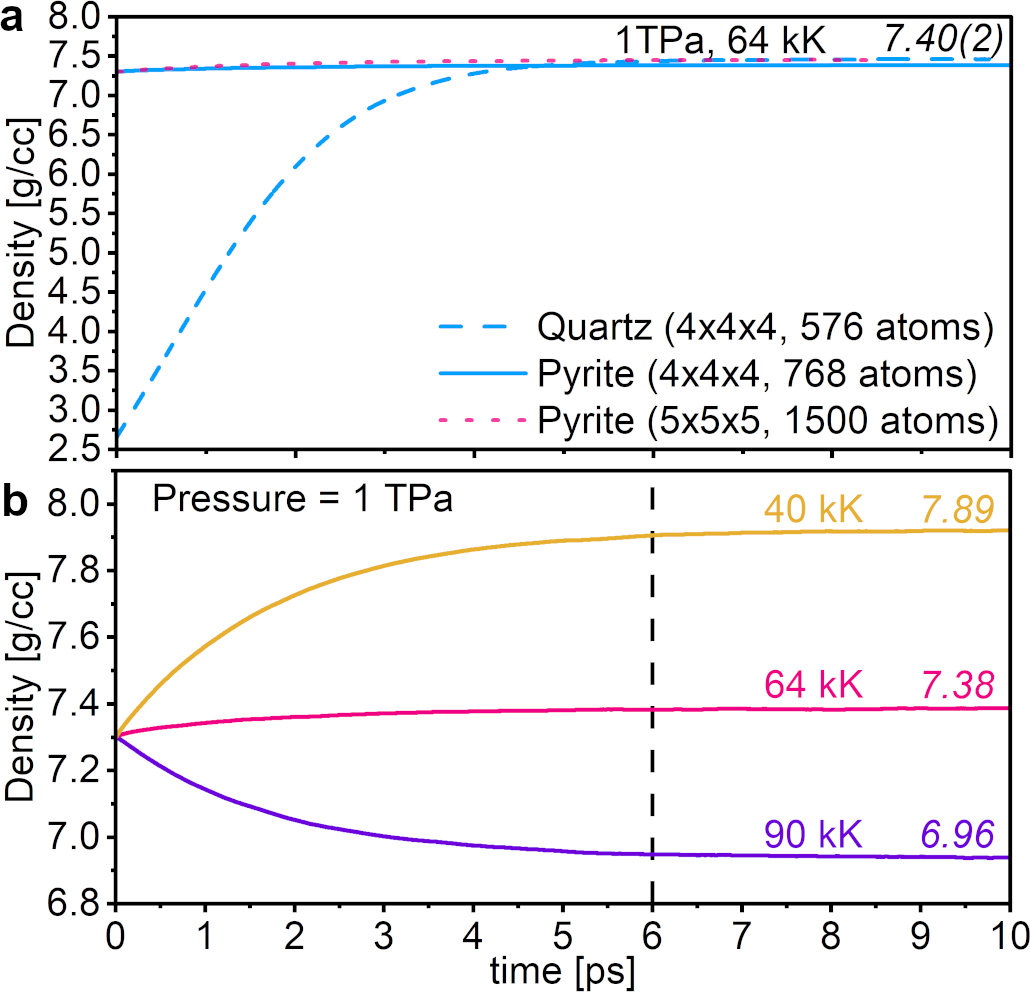}
\caption{Calculate NPT isobars at 1 TPa. (a) For the $NPT$ MD simulations, we tested a few different SiO$_2$ structures at various $P/T$ conditions: 1) a 4x4x4 supercell of compressed pyrite-type structure (768 atoms), a 2) 5x5x5 supercell of compressed pyrite-type structure (1500 atoms) and 3) a 4x4x4 supercell for quartz-type structure (576 atoms). With these tests we confirmed that the cubic 4x4x4 pyrite-type supercell was suitable to represent the behavior of SiO$_2$ at extreme $P/T$ conditions. (b) Different temperatures have then been tested (40, 64 and 90 kK) to check the response of density at these conditions.}
\label{VarCell3}
\end{figure}

$NPT$ calculations were run at 1 and at a range of temperatures from 40 to 90 kK. At 1 TPa and 64 kK (the Hugoniot temperature according to LEOS 2210 and consistent with previous experimental measurements) we calculate a density of $\sim$7.40 g/cm$^3$, in good agreement with  our experimentally measured Hugoniot densities listed in Table~\ref{table:1}. 
Analysis of the simulations show no persistent Si–O bonding, and point towards a complete dissociation. 
Due to the lack of explicit finite-electronic-temperature contributions in the interatomic potential, we did not attempt higher pressure and higher temperature simulations.

\section{Impedance Matching using a Diamond Standard}

Figure S2 shows the LEOS 9061 Hugoniot for diamond and the Hugoniot curve of quartz in P-u$_p$ space. The solid blue lines are diamond reflected Hugoniots from selected Hugoniot states and the dashed blue lines are LEOS 9061 release isentropes from the same Hugoniot states.  The difference in pressure in the determined quartz Hugoniot state as a function of the overall quartz pressure is plotted and shows that the pressure correction is modest even at multi-TPa pressures.  In this work, the impedance matching between diamond and quartz was done using a diamond reflected Hugoniot and then the pressure was corrected according to the relationship established in Fig. S2.

\begin{figure}[htb]
\centering
\includegraphics[width=12cm]{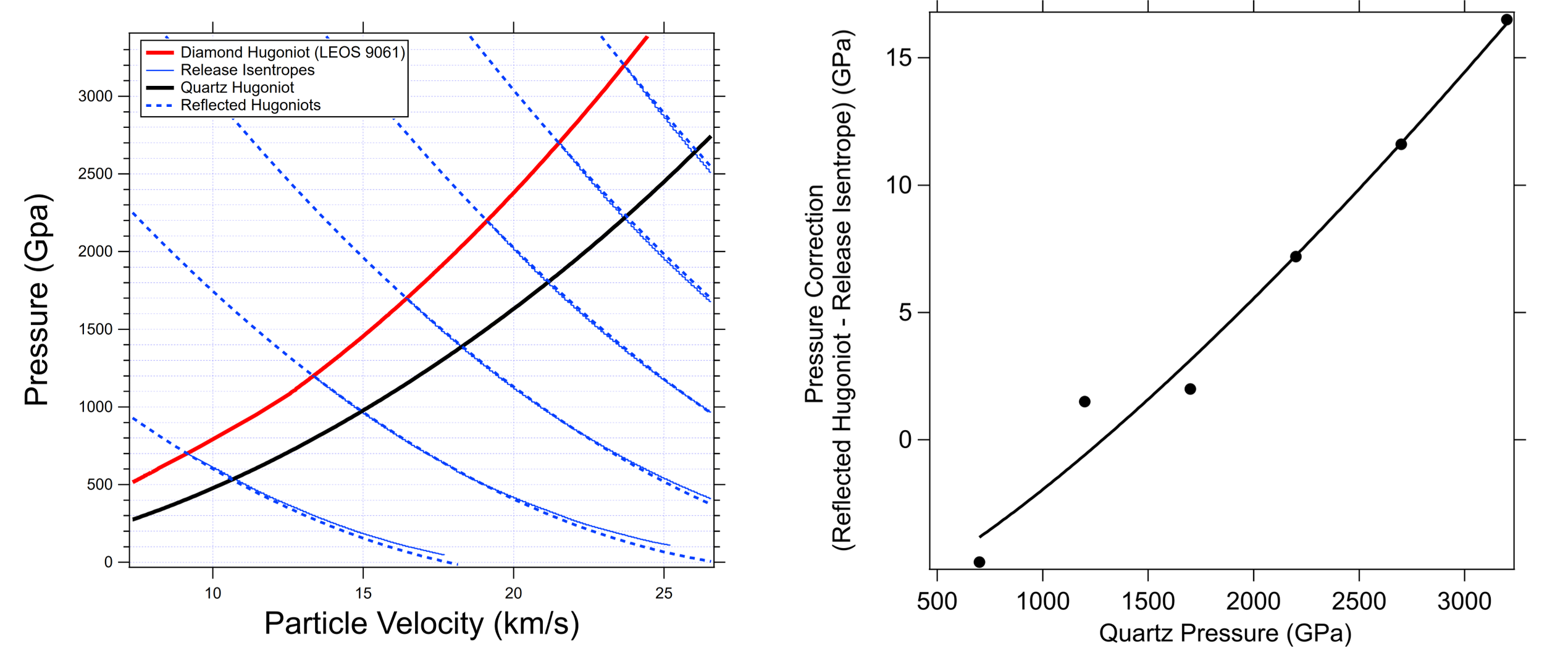}
\caption{\textbf{Impedance matching using a diamond standard. Left)} The LEOS 9061 Hugoniot of diamond and the quartz Hugoniot determined from this work is shown along with diamond reflected Hugoniots and LEOS 9061 release isentropes from various Hugoniot states. {\textbf{Right)} The difference in quartz Hugoniot pressure using a reflected Huogniot and release isentrope is demonstrated to be modest even at multi-TPa pressures.}}
\label{dim}
\end{figure}

\begin{figure}[htb]
\centering
\includegraphics[width=12cm]{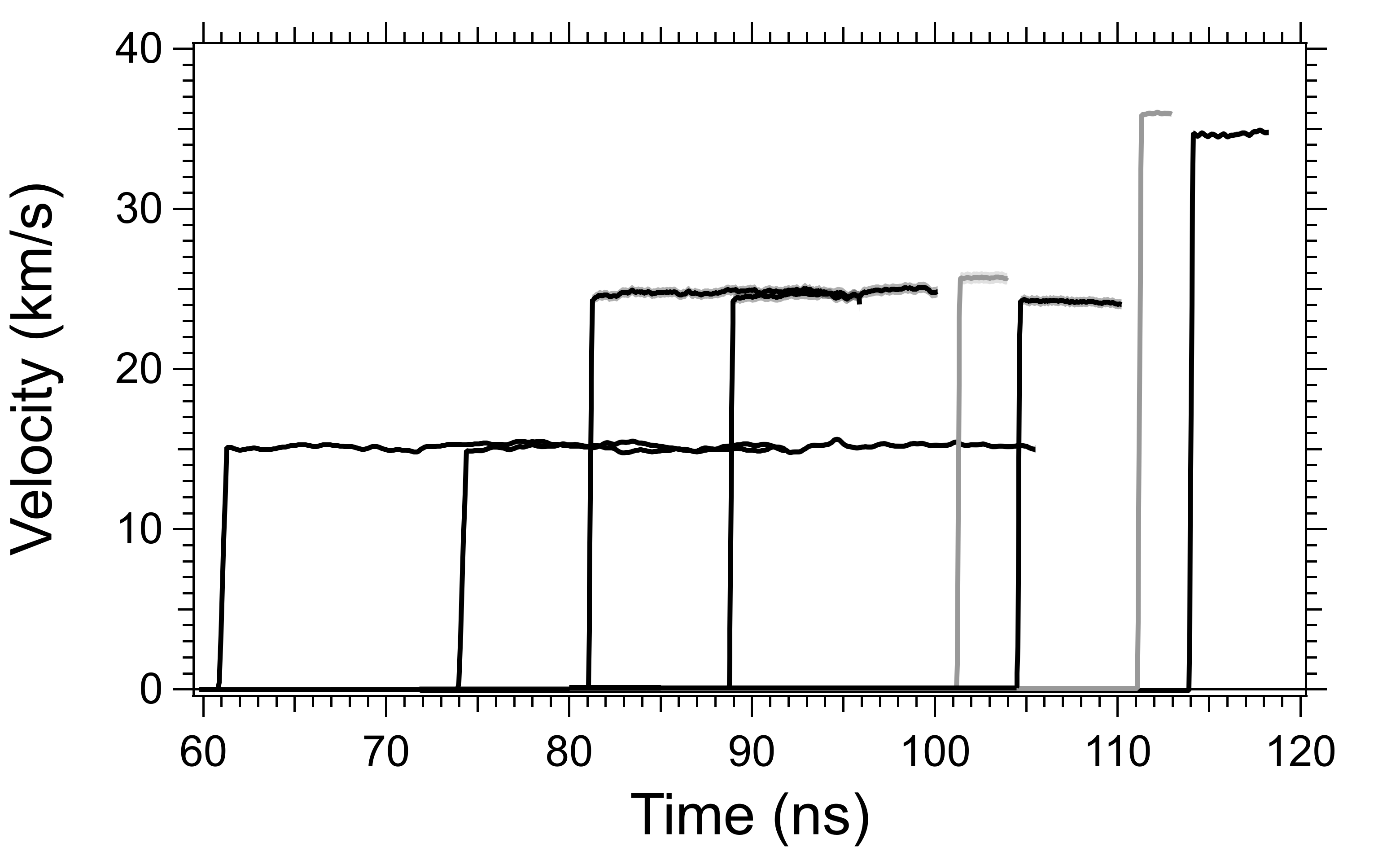}
\caption{\textbf{Analyzed VISAR velocity traces} Data from experiments which used stepped Al standards are shown which reached peak pressures of $\sim$0.35 TPa (S320) and $\sim$1 TPa (S326). Data from experiments which used single crystal diamond standards are also shown with peak pressures of $\sim$1 TPa (S330) and $\sim$2.4 TPa (S322).  The measured diamond shock velocities are plotted in gray).  The velocity data shows the steadiness and duration of the pressure drive as a function of peak pressure. Velocity traces for each shot have been shifted in time for clarity.}
\label{vis}
\end{figure}

\begin{figure}[htb]
\centering
\includegraphics[width=12cm]{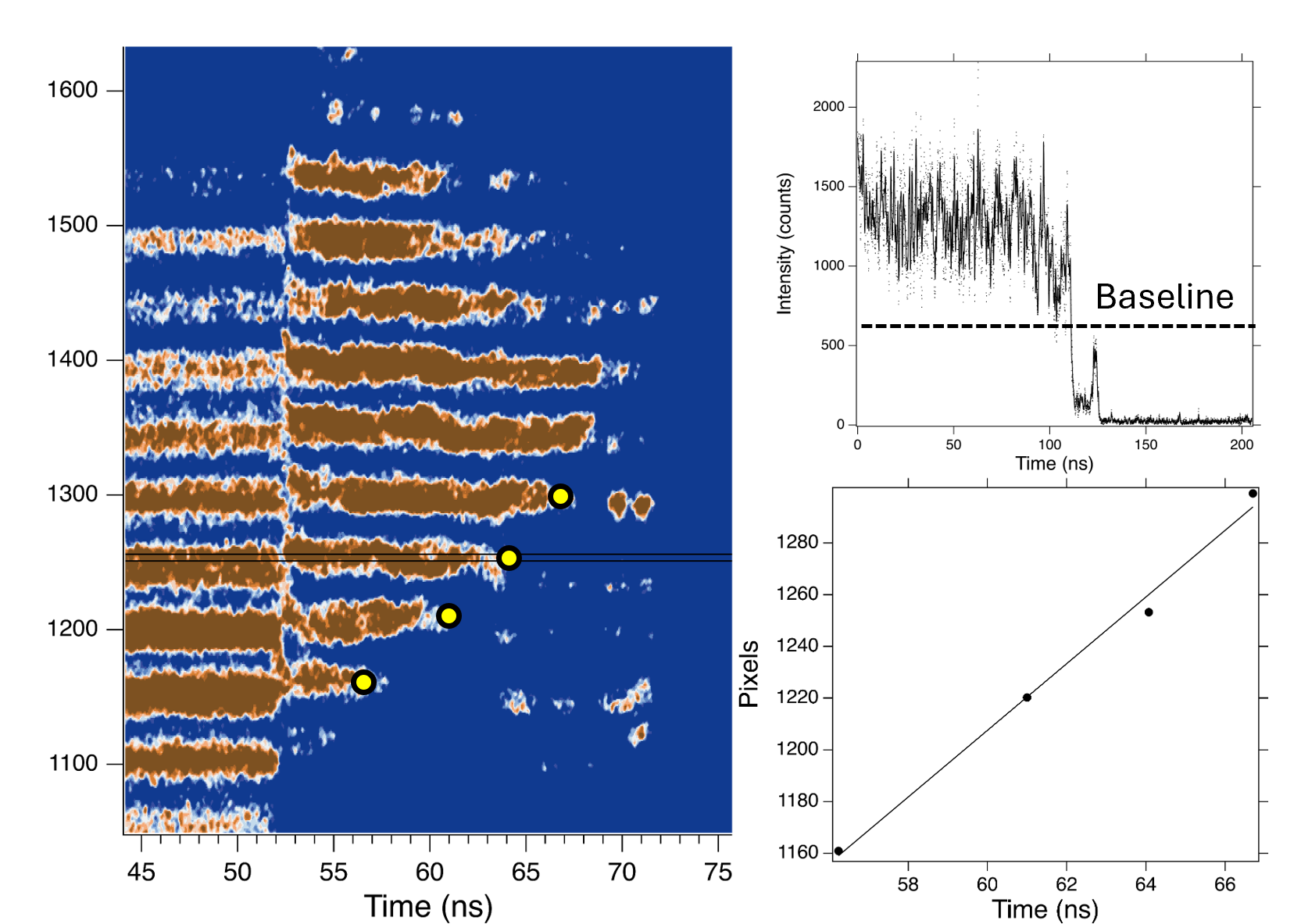}
\caption{\textbf{Release wave angle determination} The release wave angle $\alpha$ used to determine the sound velocity of quartz was determined by measuring the position and time coordinates at which the reflected fringe intensities dropped below its base line value (yellow markers). Fitting a straight line to these markers gave the gradient and uncertainty used in equation 5 of the main paper to determine $\alpha$ which is then used in equation 2 of the main paper to determine the sound velocity at a given Hugoniot state. }
\label{rel}
\end{figure}

\begin{figure}[htb]
\centering
\includegraphics[width=12cm]{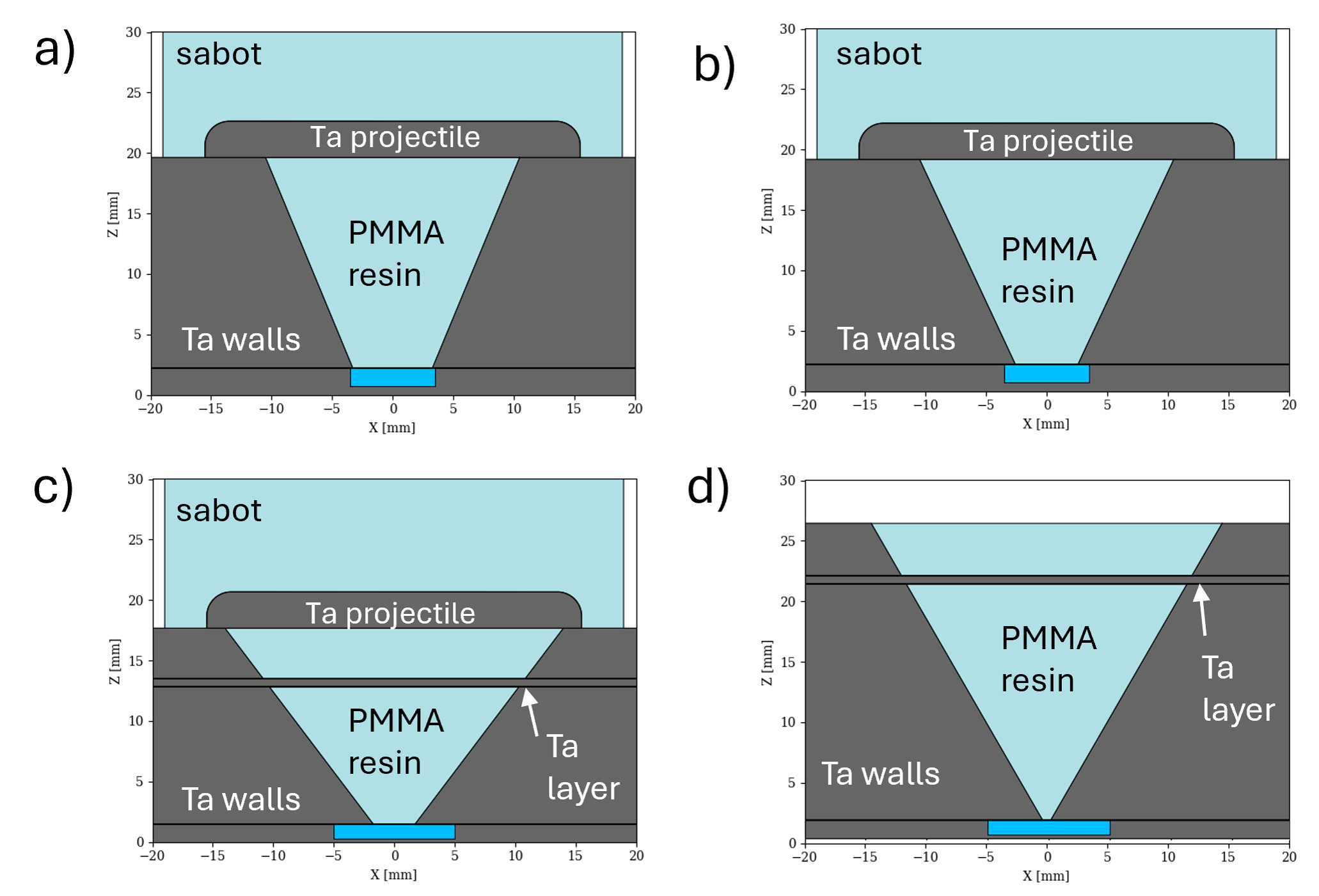}
\caption{\textbf{APEX designs used in this work. a)} APEX 1 was a simple conical amplifier with a cone angle of 45$^{\circ}$ and achieved an output pressure in quartz of 342 GPa. \textbf{b)} APEX 2 was the same as APEX 1 but with a cone angle of 50$^{\circ}$.  The steeper angle enabled a slightly higher quartz output pressure of 376 GPa. \textbf{c} APEX 3 had a 74$^{\circ}$ cone containing an embedded tantalum layer. The greater convergence relative to APEXs 1 and 2 enabled a quartz output pressure of $\sim$1 TPa to be achieved. \textbf{d} APEX 4 used a 61.6$^{\circ}$ cone with an embedded tantalum layer and a greater degree of convergence, giving an output diameter of 725 $\mu$m. It produced peak quartz pressures of approximately 2.4 TPa in quartz.}
\label{Amps}
\end{figure}

\begin{figure}[htb]
\centering
\includegraphics[width=12cm]{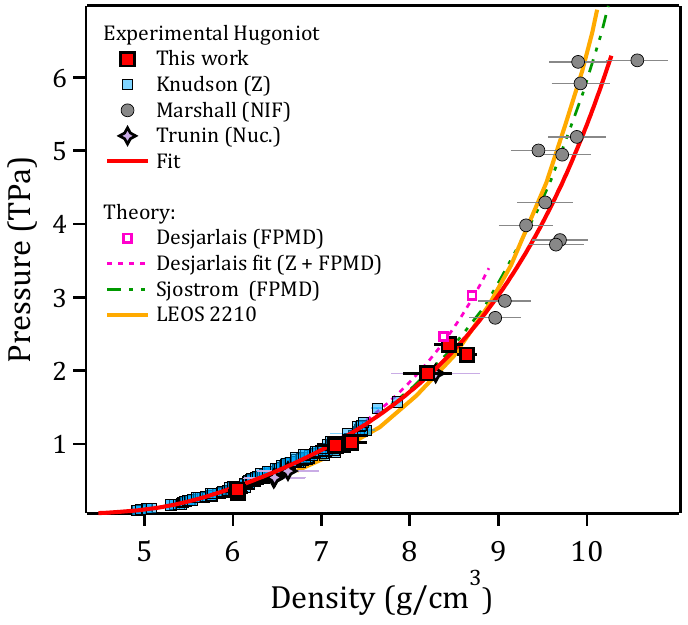}
\caption{\textbf{Hugoniot of quartz in pressure-density space to beyond 6 TPa.} Experimental data and models are the same as in Figure 2b) of the main paper but the Hugoniot of LEOS 2210 has been added for comparison and the high pressure data from Marshall et al are shown.}
\label{Prho}
\end{figure}

\begin{center}
\begin{table*}
\caption{\centering \large Summary of target thickness and shock transit time data in experiments which used an aluminum standard.}
\label{table:1}
\large
\begin{tabular}{|p{1.4cm}|p{2cm}|p{2cm}|p{2cm}|p{2.2cm}|}
 \hline
Shot ID & X & $\Delta$ t & U$_S^{Al}$ & P$^{Al}$ \\
 & ($\mu$m) & (ns) & (km/s) & (TPa) \\
  \hline
 320 & 209.8$\pm$0.1 & 13.01$\pm$0.06 & 16.13$\pm$0.09 & 0.359$\pm$0.002 \\
  \hline
318 & 208.7$\pm$0.1 & 12.52$\pm$0.06 & 16.67$\pm$0.09 & 0.392$\pm$0.003 \\
 \hline
 327 & 197.5$\pm$0.1 & 8.07$\pm$0.01 & 24.47$\pm$0.07 & 1.013$\pm$0.005 \\
  \hline
326 & 199.7$\pm$0.1 & 8.06$\pm$0.01 & 24.78$\pm$0.07 & 1.044$\pm$0.005 \\
 \hline
\end{tabular}
\end{table*}
\end{center}

\begin{center}
\begin{table*}
\caption{\centering \large Summary of the experiments which produced sound velocity and gr\"{u}neisen parameter data and the associated Hugoniot parameters that were determined in the same experiment.  Each VISAR leg provided an independent measurement of C$_B$}
\begin{tabular}{|p{1.4cm}|p{2cm}|p{2cm}|p{2cm}|p{2.2cm}|p{2cm}|}
 \hline
Shot ID & $U_s$ & P & $\rho$ & C$_B$ & $\gamma$ \\
 & (km/s) & (TPa) & (g/cm$^3$) & (km/s) &  \\
  \hline
 320a & 15.15$\pm$0.1 & 0.342$\pm$0.004 & 6.056$\pm$0.112 & 15.51$\pm$0.37 & 0.685$\pm$0.055 \\
  \hline
  320b & 15.15$\pm$0.1 & 0.342$\pm$0.004 & 6.056$\pm$0.112 & 14.98$\pm$0.26 & 0.756$\pm$0.042 \\
  \hline
  318a & 15.9$\pm$0.08 & 0.376$\pm$0.004 & 6.049$\pm$0.099 & 15.60$\pm$0.31 & 0.721$\pm$0.051 \\
 \hline
  318b & 15.9$\pm$0.08 & 0.376$\pm$0.004 & 6.049$\pm$0.099 & 15.29$\pm$0.81 & 0.759$\pm$0.111 \\
 \hline
  326a & 24.59$\pm$0.24 & 1.023$\pm$0.008 & 7.336$\pm$0.182 & 18.40$\pm$1.06 & 0.629$\pm$0.084 \\
  \hline
  326b & 24.59$\pm$0.24 & 1.023$\pm$0.008 & 7.336$\pm$0.182 & 17.79$\pm$0.31 & 0.674$\pm$0.043 \\
  \hline
  330a & 24.25$\pm$0.23 & 0.98$\pm$0.012 & 7.158$\pm$0.198 & 19.57$\pm$0.42 & 0.553$\pm$0.052 \\
  \hline
  331a & 33.13$\pm$0.32 & 1.967$\pm$0.024 & 8.195$\pm$0.275 & 24.56$\pm$1.422 & 0.493$\pm$0.075  \\
 \hline
  331b & 33.13$\pm$0.32 & 1.967$\pm$0.024 & 8.195$\pm$0.275 & 24.46$\pm$0.97 & 0.499$\pm$0.057  \\
 \hline
\end{tabular}
\end{table*}
\end{center}

\begin{table*}[t] \centering \caption{Reanalysed impedance-matching results for liquid deuterium. Uncertainties are combined symmetric $1\sigma$ values obtained from the Monte Carlo uncertainty propagation.} \label{tab:d2_impedance_matching} \setlength{\tabcolsep}{4.0pt} \renewcommand{\arraystretch}{1.08} \resizebox{\textwidth}{!}{ \begin{tabular}{ l c c c c c c c c c } \toprule \specialrule{0.4pt}{1.0pt}{0pt} \textbf{Shot} & \makecell{\boldmath$\rho_{0}^{Q}$\\ \textbf{(\si{\gram\per\centi\metre\cubed})}} & \makecell{\boldmath$\rho_{0}^{D}$\\ \textbf{(\si{\gram\per\centi\metre\cubed})}} & \makecell{\boldmath$U_{s}^{Q}$\\ \textbf{(\si{\kilo\metre\per\second})}} & \makecell{\boldmath$U_{s}^{D}$\\ \textbf{(\si{\kilo\metre\per\second})}} & \makecell{\boldmath$u_{p}^{D}$\\ \textbf{(\si{\kilo\metre\per\second})}} & \makecell{\boldmath$P_{D}$\\ \textbf{(\si{\giga\pascal})}} & \makecell{\boldmath$\rho_{D}$\\ \textbf{(\si{\gram\per\centi\metre\cubed})}} & \boldmath$\eta_{D}$ & \boldmath$\gamma_{eff}$ \\ \midrule 80944 & 2.65 & 0.174 & $40.50 \pm 0.13$ & $60.80 \pm 0.17$ & $46.60 \pm 0.45$ & $493.00 \pm 4.90$ & $0.745 \pm 0.025$ & $4.282 \pm 0.143$ & 0.470 \\ 80945 & 2.65 & 0.173 & $42.56 \pm 0.13$ & $64.33 \pm 0.17$ & $49.37 \pm 0.48$ & $549.40 \pm 5.45$ & $0.744 \pm 0.025$ & $4.299 \pm 0.144$ & 0.470 \\ 80955 & 2.65 & 0.174 & $34.41 \pm 0.13$ & $50.55 \pm 0.17$ & $38.55 \pm 0.36$ & $339.06 \pm 3.33$ & $0.733 \pm 0.024$ & $4.212 \pm 0.137$ & 0.470 \\ 82517$^{a}$ & 2.65 & 0.173 & $27.06 \pm 0.16$ & $38.10 \pm 0.24$ & $29.28 \pm 0.31$ & $192.99 \pm 2.29$ & $0.747 \pm 0.031$ & $4.319 \pm 0.182$ & 0.552 \\ 82518$^{a}$ & 2.65 & 0.173 & $34.80 \pm 0.14$ & $51.12 \pm 0.22$ & $39.10 \pm 0.38$ & $345.83 \pm 3.57$ & $0.736 \pm 0.026$ & $4.254 \pm 0.150$ & 0.470 \\ 82525$^{a}$ & 2.65 & 0.173 & $19.75 \pm 0.15$ & $25.51 \pm 0.20$ & $19.78 \pm 0.23$ & $87.28 \pm 1.17$ & $0.770 \pm 0.039$ & $4.449 \pm 0.224$ & 0.524 \\ 82526$^{a}$ & 2.65 & 0.174 & $29.68 \pm 0.22$ & $42.34 \pm 0.25$ & $32.59 \pm 0.40$ & $240.13 \pm 3.21$ & $0.756 \pm 0.036$ & $4.344 \pm 0.204$ & 0.518 \\ 82517$^{b}$ & 2.65 & 0.173 & $20.89 \pm 0.19$ & $27.61 \pm 0.23$ & $21.24 \pm 0.29$ & $101.46 \pm 1.55$ & $0.750 \pm 0.041$ & $4.335 \pm 0.238$ & 0.549 \\ 82518$^{b}$ & 2.65 & 0.173 & $27.81 \pm 0.15$ & $39.06 \pm 0.21$ & $30.27 \pm 0.30$ & $204.52 \pm 2.24$ & $0.768 \pm 0.031$ & $4.442 \pm 0.179$ & 0.542 \\ 82526$^{b}$ & 2.65 & 0.174 & $23.38 \pm 0.19$ & $31.82 \pm 0.24$ & $24.48 \pm 0.30$ & $135.54 \pm 1.87$ & $0.754 \pm 0.037$ & $4.335 \pm 0.214$ & 0.572 \\ \specialrule{0.4pt}{0pt}{1.0pt} \bottomrule \end{tabular}} \begin{flushleft} \footnotesize $^{a}$ First experimental configuration. $^{b}$ Second experimental configuration. \end{flushleft} \end{table*}



\clearpage
\backmatter

\bmhead{Acknowledgments}
Part of this work was performed under the auspices of the U.S. Department of Energy by the Lawrence Livermore National Laboratory under Contract No. DE-AC52-07NA27344.
This work used the Cirrus UK National Tier-2 HPC Service at EPCC (http://www.cirrus.ac.uk) funded by the University of Edinburgh and EPSRC (EP/P020267/1). This work was supported by the Engineering and Physical Sciences Research Council [grant number EP/V062654/1].

\section*{Declarations}
\subsection{Author Contributions}
M.G.G. and J.S.S. conceived the work. M.G.G., J.R., B.D., I.E., P.J., J.S., K.O and H.D. performed the experiments. S.R., C.J.P. performed the supporting first-principles calculations. R.B and R.L.D. and V.B.M. ran hydrodynamic simulations for amplifier design. M.G.G. analyzed the data with assistance from R.F.S. and J.S.S.. M.G.G. wrote the paper. All co-authors commented critically on the manuscript.
\subsection{Competing Interests}
The authors declare no competing interests.

\providecommand{\noopsort}[1]{}\providecommand{\singleletter}[1]{#1}%



\end{document}